\documentclass[11pt]{article}%
\usepackage{graphicx,cite,amsmath,comment,amsfonts,amssymb,mathtools,svg,float,xcolor,braket,amsthm,algorithm,algpseudocode,dsfont,tikz}
\usepackage{relsize,wasysym}
\usepackage{subcaption}
\usepackage[hidelinks]{hyperref}
\usepackage{cite,mathtools,dsfont,soul}
\usepackage[shortlabels]{enumitem}
\usepackage{multirow}

\providecommand{\U}[1]{\protect\rule{.1in}{.1in}}

\newcommand{\df}[2]{\frac{\text{d} \, #1}{\text{d} #2}}

\begin{document}

\title{The NIMFA conjecture - a proof for humans}

\author{Robin Persoons and Piet Van Mieghem}
\maketitle

\begin{abstract}
We reformulate a nice AI generated proof of our NIMFA conjecture in \cite{persoons2024transition} on the SIS prevalence $y(t)$, which is the average fraction of infected nodes at time $t$: Below the SIS epidemic threshold, where the basic reproduction number $R_0  = 1$, the SIS prevalence satisfies, 
\begin{equation*}
    y(t) \leq \frac{1- R_0}{e^{(1-R_0)t} - R_0} \leq \frac{1}{1+t}.
\end{equation*}
\end{abstract}

\section{Introduction}
Markovian SIS epidemics on a graph $G$ with $N$ nodes can be upperbounded by the $N$-Intertwined Mean-Field Approximation (NIMFA) \cite{vanmieghem2008virus,PVM_N_intertwined_Computing2011}. The NIMFA governing equation describes the evolution of the infection probability $v_i(t)$ of each node $i$ in the graph $G$ at time $t$,
\begin{equation}
  \df{v_i(t)}{t}  = - \delta v_i +  \beta (1-v_i) \sum_{j=1}^N a_{ij}v_j(t),
  \label{NIMFA1}
\end{equation}
where $\delta$ is the curing rate, $\beta$ is the infection rate and $a_{ij}$ are the elements of the adjacency matrix $A$. The NIMFA epidemic threshold \cite{vanmieghem2008virus} is $\tau_c^{(1)} = \frac{1}{\lambda_{1}(A)}$, where $\lambda_{1}(A)$ is the largest eigenvalue of the adjacency matrix $A$. The basic reproduction number equals $R_0=\frac{\tau}{\tau_c^{(1)}}$. If the effective infection rate $\tau = \frac{\beta}{\delta}$ is above the epidemic threshold $\tau_c^{(1)}$, equivalent to $R_0>1$, then the SIS epidemic will persist, while below and at the epidemic threshold $\tau_c^{(1)}$ or $R_0 \leq 1$, the SIS epidemic will die out.

Persoons et al. \cite{persoons2024transition} have stated an elegant conjecture about NIMFA, namely that the prevalence, or average fraction of infected nodes $y(t) = \frac{1}{N} \sum_{i=1}^N v_i(t)$ is bounded below the threshold $\tau \leq \tau_c^{(1)}$ by 
\begin{equation}\label{eq:conjbound}
    y(t) \leq \frac{1}{1+t},
\end{equation}
when the curing rate is normalized ($\delta =1$) without loss of generality. Equality in (\ref{eq:conjbound}) holds if and only if the graph $G$ is regular and $\tau = \tau_c^{(1)}$. The conjecture (\ref{eq:conjbound}) is interesting due to the simplicity of the bound $\frac{1}{1+t}$ and its wide range of validity. Since the NIMFA prevalence upperbounds the expected Markovian SIS, the bound (\ref{eq:conjbound}) also holds for the Markovian prevalence. Additionally, it can be applied piecewise to temporal networks, if their dynamics are not infinitely fast.

\subsection{Historical events}
On 26 October 2026, the second author has received an email from Wenlin Zhang, a PhD student working on AI at the National University of Singapore, with a strong interest in mathematics. Wenlin works with Haobo Ma on trureturing\footnote{https://github.com/the-omega-institute/trureturing}, an open research project exploring mathematical structures through AI-assisted discovery and formal proofs. That first email found a counter example (by Lean 4) on a question in \cite[Section 7]{PVM_Spectral_Degree_Exponent} whether the spectral degree exponent $q$ (SDE) of a graph would be submodular. Since Achterberg and Van Mieghem found the question rather easy in retrospective, they have asked Wenlin a more complicated question: ``Does there exist a graph family for which the SDE $q$ grows faster than for the path graph $P_N$, which grows linear $q_N=aN+b$ in $N$ (as shown in \cite[Section 5.1]{PVM_Spectral_Degree_Exponent})." Alternatively, finding stronger upper or lower bounds than \cite[Eq. (4.6)]{PVM_Spectral_Degree_Exponent} would be a tremendous improvement. On 3 November 2026, Van Mieghem already received the answer: Among connected simple nonregular unweighted graphs, the spectral degree exponent can grow quadratically in the number $N$ of nodes, and quadratic growth is also the largest possible order. If $Q_N$ is the maximum SDE on graphs with $N$ nodes, then it holds that
$(\frac{1}{2e} + o(1)) N^{2} \leq Q_N < \frac{5}{2 e}N^{2}$. This AI result was wonderful! Achterberg has spent some time to check/decipher the AI generated proof and eventually concluded that it was correct! Surprised by the power of AI, Achterberg and Van Mieghem have asked Wenlin and Haobo on 10 November 2025 to prove the above formulated conjecture (\ref{eq:conjbound}).  
More time now elapsed. On 24 November 2026, our acquaintances Wenlin Zhang and Haobo Ma reported that Conjecture (\ref{eq:conjbound}) does have a proof, although it was not a new result of their AI software. Their AI machine has found an {\em anonymous} preprint \cite{anonymous_2026_23856194} dated 1 November 2026. This time, the first author, Persoons, took over the role of Achterberg and devoted time to unravel the AI proof. 

The manuscript \cite{anonymous_2026_23856194} contains an extensive analysis of our paper \cite{persoons2024transition}, including a proof of conjecture \eqref{eq:conjbound}. In Section \ref{sec:AI} below, we summarize the beautiful findings in \cite{anonymous_2026_23856194}. In this paper, originally written as an epilogue in the PhD thesis of the first author ``Epidemics on Temporal Networks" \cite{persoons2026thesis}, we present a ``proof for humans".

\section{Summary of the AI report \cite{anonymous_2026_23856194}}\label{sec:AI}
The main results in \cite{anonymous_2026_23856194} are a proof of the bound \eqref{eq:conjbound} and a second conjecture from \cite{persoons2024transition}, which states that, above the epidemic threshold $\tau > \tau_c^{(1)}$, the prevalence difference $|y(t) - y_{\infty}| \leq \frac{1}{1+t}$, provided that $y(0) \geq y_{\infty}$. The AI-proof \cite{anonymous_2026_23856194} proves more than only our bound \eqref{eq:conjbound}. Firstly, it considers heterogeneous and non-normalized curing rates $\delta_i$ for each node $i$. Secondly, it derives as part of the proof a tighter bound (see \eqref{eq:betterbound} below) away from the threshold. Lastly, it considers a weighted average $y_w(t) = \frac{1}{W}\sum_{i=1}^N w_i v_i(t)$ and defines restrictions on the $N \times N$ infection rate matrix $B$, such that $y_w(t)$ falls inside the derived bounds. For the second conjecture, the AI machine \cite{anonymous_2026_23856194} restricts itself to normalized curing rates $\delta_i = 1$ and a symmetric, irreducible infection matrix $B$.

The manuscript \cite{anonymous_2026_23856194} also shows numerical counter-examples: i) both conjectures do not hold on directed graphs/asymmetric infection matrices and ii) one of our bounds (Eq. (20) in \cite{persoons2024transition}), derived in the limit of $\tau \downarrow \tau_c^{(1)}$, but in our experiments seemingly valid for $\tau > \tau_c^{(1)}$, does \emph{not} generally hold above the threshold.

Lastly, the manuscript \cite{anonymous_2026_23856194} includes some very technical results, including the slope $\kappa(G)$ such that $y(t) \approx \frac{\kappa(G)}{t}$ at the threshold for non-regular graphs. Additionally, the AI machine investigates how the prevalence $y(t)$ compares to the largest infection probabilities $v_i$ in a graph. It finds that, at the threshold, even a small $\kappa(G)$ can hide a core of well-connected nodes with infection probabilities $v_i$ that decay significantly slower than the prevalence at a rate that can grow in $N$ as $\frac{N^{\frac{1}{3}}}{t}$ .

\section{Proof outline}

In the proof of \eqref{eq:conjbound}, for each node $i$ in the graph $G$, the NIMFA equation (\ref{NIMFA1}) is rewritten as
\begin{equation}
    v_i'(t) = - v_i + (1-v_i) (Bv)_i,
    \label{NIMFA2}
\end{equation}
where $B = \beta A$ is a $N\times N$ symmetric matrix and we have assumed $\delta =1$ without loss of generality.

Our simplified proof, compared to the one in \cite{anonymous_2026_23856194}, is slightly less general. However, our proof does also cover the stronger bound

\begin{equation}\label{eq:betterbound}
y(t) \leq \frac{1- R_0}{e^{(1-R_0)t} - R_0},
\end{equation}
which holds when the basic reproduction number $R_0 = \frac{\tau}{\tau_c^{(1)}} < 1$ (i.e. strictly below the epidemic threshold). Equation \eqref{eq:betterbound} is new and was not part of any conjecture in \cite{persoons2024transition}.\\

The proof is structured as following:

\begin{itemize}
    \item Instead of considering the infection probability $v_i(t)$ of node $i$ at time $t$, we consider the non-linear transformation $h(v_i(t))$, where the function $h(s) = -s - \log(1-s)$.
    \item The transformed prevalence $H = \frac{1}{N}\sum_{i=1}^N h(v_i(t))$ is an upperbound of $h({y(t)})$ by Jensen's Inequality (see, for example, \cite{Hardy_inequality}), which states that for any convex function $f(x)$ and any non-negative set of weights $\alpha_k$, such that $\sum_{k=1}^N \alpha_k = 1$, 
    \begin{equation}\label{eq:jensen}
        f\left(\sum_{k=1}^N \alpha_k x_k \right) \leq \sum_{k=1}^N \alpha_k f(x_k).
    \end{equation}
    \item Using properties of the function $\eta = h(s)$ and its inverse function $s=h^{-1}(\eta)$, we derive that $h^{-1}(H) \geq y(t)$ can be upperbounded by a function $z(t)$, that obeys a Riccati differential equation, which is analytically solvable. The function $z(t)$ is bounded by $\frac{1}{1+t}$ below the epidemic threshold which proves the conjecture \eqref{eq:conjbound}. The stronger bound \eqref{eq:betterbound} follows directly from the analytical form of $z(t)$.
\end{itemize}

\section{Proof for humans}
\subsection{The function $h(s) = -s - \log(1-s)$}
Central in the proof is the function 
\begin{equation}\label{eq:h}
h(s) = -s - \log(1-s), \quad s\in[0,1),    
\end{equation}

which has the following properties:
\begin{itemize}
    \item The derivative $h'(s) = \frac{s}{1-s} > 0$, for real $0< s < 1$ and thus $h(s)$ is strictly increasing on $(0,1)$, which can be extended to $[0,1)$ using its continuity on $[0,1)$.
    \item The second derivative $h''(s) = \frac{1}{(1-s)^2} > 0$ for $s \in [0,1)$ and thus $h(s)$ is strictly convex on $[0,1)$.
    \item Because $h(s)$ is strictly increasing on $[0,1)$ its inverse $h^{-1}: [0,\infty) \rightarrow [0,1)$ exists and is well-defined\footnote{The inverse $h^{-1}(s)$ can be written in terms of the Lambert $W$-function \cite{corless1996lambert}, which is the solution of $W(z) e^{W(z)} = z$. Indeed, $h^{-1}(s) = 1  + W(-e^{-1-s})$. The Lambert $W$-function appears also in the exact expression of the fraction of recovered individuals at infinity in mean-field SIR \cite{PVM_Exact_KMK}.}.
    \item Moreover, $h(s)$ is strictly increasing and convex, which implies that $h^{-1}$ is strictly increasing and concave.
\end{itemize}

\subsection{Proof of Inequalities \eqref{eq:conjbound} and \eqref{eq:betterbound}}

We define the transformed prevalence $H$,
\begin{equation*}
    H(t) = \frac{1}{N}\sum_{i=1}^N h(v_i(t))
\end{equation*}
whose derivative (with respect to the time $t$) is, by the chain rule,
\begin{equation*}
    H'(t) = \frac{1}{N} \sum_{i=1}^N h'(v_i(t))v_i'(t),
\end{equation*}
where $h'(s) = \frac{s}{1-s}$ and $v_i'(t)$ is given by the NIMFA governing equation \eqref{NIMFA2}:
\begin{align*}
       H'(t) &= \frac{1}{N} \sum_{i=1}^N \frac{v_i}{1-v_i}\left(- v_i + (1-v_i)(Bv)_i\right)\\
       &= \frac{1}{N} \sum_{i=1}^N \left(- \frac{v_i^2}{1-v_i}\right) + \frac{1}{N}\sum_{i=1}^N v_i(Bv)_i
\end{align*}
Now, we can bound the second term from above with the Rayleigh quotient \cite[{\bf art.} 251]{VanMieghem2023graphspectra}, because the infection matrix $B$ is symmetric:
\begin{equation*}
    \sum_{i=1}^N v_i(Bv)_i = v^T(t)Bv(t) \leq \lambda_1(B)||v(t)||_2^2 = \lambda_1(B)\sum_{i=1}^N v_i^2.
\end{equation*}
The largest eigenvalue of $B$ is $\lambda_1(B) = \beta\lambda_1(A) = \tau \lambda_1(A) = R_0$, where $R_0 = \frac{\tau}{\tau_c^{(1)}}$ is the basic reproduction number. We substitute the Rayleigh bound and find:

\begin{equation*}
    H'(t) \leq \frac{1}{N} \sum_{i=1}^N \left(- \frac{v_i^2}{1-v_i}\right) + \frac{R_0}{N}\sum_{i=1}^N v_i^2 = \frac{1}{N} \sum_{i=1}^N \left(- \frac{v_i^2}{1-v_i} + R_0v_i^2\right).
\end{equation*}

If we define $q_{r}(s) = \frac{s^2}{1-s} - r s^2$ and $\Phi_{r}(s) = q_{r}(h^{-1}(s))$, then the above inequality becomes:
\begin{equation}\label{eq:dinges}
   H'(t) \leq - \frac{1}{N} \sum_{i=1}^N  \Phi_{R_0}(h(v_i)).
\end{equation}

As demonstrated in Appendix \ref{app:convex}, $\Phi_{R_0}$ is convex, so that we can apply Jensen's Inequality \eqref{eq:jensen}, with weights $\alpha_k = \frac{1}{N}$:

\begin{equation*}
     \sum_{i=1}^N \frac{1}{N} \Phi_{R_0}(h(v_i)) \geq \Phi_{R_0}\left(  \sum_{i=1}^N \frac{1}{N}h(v_i)\right),
\end{equation*}
which is, with the definition $H = \frac{1}{N}\sum_{i=1}^Nh(v_i(t))$
\begin{equation*}
    -\Phi_{R_0}\left(H\right) \geq - \sum_{i=1}^N \frac{1}{N} \Phi_{R_0}(h(v_i)) \geq H'(t),
\end{equation*}
where the second inequality follows from \eqref{eq:dinges}. We end with the inequality
\begin{equation*}
    H'(t) \leq -\Phi_{R_0}(H).
\end{equation*}

Assume that the function $\eta(t)$ solves the differential equation $\eta'(t) = - \Phi_{R_0}(\eta(t))$. If $\eta(0) \geq H(0)$, then we have $\eta(t) \geq H(t)$ for all times $t\geq0$. We define $z(t)$ by $\eta(t) = h(z(t))$, or equivalently, $z(t) = h^{-1}(\eta(t))$, leading to
\begin{equation}\label{eq:blabla}
   h(y(t)) = h\left(\sum_{i=1}^N \frac{1}{N} v_i(t)\right) \leq H(t) \leq \eta(t),
\end{equation}
where the first inequality again follows from Jensen's inequality \eqref{eq:jensen}. Because $h^{-1}$ is strictly increasing, transforming each term in \eqref{eq:blabla} by $h^{-1}$ yields:
\begin{equation*}
   y(t) = \sum_{i=1}^N \frac{1}{N} v_i(t) \leq h^{-1}(H(t)) \leq z(t).
\end{equation*}
Thus, $z(t)$ is an upperbound for the prevalence $y(t)$. It turns out that $z(t)$ is the solution of a scalar Riccati equation. We can derive the Riccati equation directly from the definition $\eta(t) = h(z(t))$:
\begin{equation*}
    \eta'(t) = h'(z(t))z'(t) = \frac{z(t)}{1-z(t)}z'(t),
\end{equation*}
with $\eta'(t) = - \Phi_{R_0}(\eta(t)) = - q_{R_0}(z(t))$, we have
\begin{equation*}
    \frac{z(t)}{1-z(t)}z'(t) = - \left(\frac{(z(t))^2}{1-z(t)}-  R_0 (z(t))^2\right),
\end{equation*}
simplified,
\begin{equation}\label{eq:Riccati}
    z'(t) = (R_0-1)z(t) - R_0 (z(t))^2.
\end{equation}
Equation \eqref{eq:Riccati} is a scalar Riccati equation, which can be solved exactly (see e.g. \cite[Appendix C]{PVM_bounds_SIS_prevalence}),
\begin{equation*}
z(t) =    \begin{cases}
\begin{tabular}{ll}
            $\frac{\left(R_0-1\right)z(0)e^{(R_0-1)t}}{(R_0-1)- R_0 z(0)+ R_0z(0)e^{(R_0-1)t}}$ & $\textnormal{if }R_0\neq0\textnormal{ and }R_0\neq 1,$\\
            $\frac{z(0)}{1+z(0)t}$ & $\textnormal{if }R_0 =1,$\\
            $z(0)e^{- t}$ &$ \textnormal{if }R_0 = 0.$
\end{tabular}
\end{cases}
\end{equation*}

Finally, after upper-bounding $z(0)= 1$, we find:

\begin{equation*}
y(t) \leq z(t) =    \begin{cases}
\begin{tabular}{ll}
            $\frac{1- R_0}{e^{(1-R_0)t} - R_0}$ & $\textnormal{if }R_0\neq 1,$\\
            $\frac{1}{1+t}$ & $\textnormal{if }R_0 =1,$
\end{tabular}
\end{cases}
\end{equation*}
where we multiplied the first case where $R_0 \neq 1$ with $- e^{-(R_0-1)t}$. 

The solution of $z(t)$ when $R_0 \neq 1$ proves the bound \eqref{eq:betterbound} for $R_0 < 1$ directly.
It follows from the tangent inequality $e^{(1-R_0)t } \geq 1 + (1 - R_0)t$, that $e^{(1-R_0)t} - R_0 \geq (1+t)(1-R_0)$, such that $\frac{1- R_0}{e^{(1-R_0)t} - R_0} \leq \frac{1}{1+t}$. Thus, for $R_0 \leq 1$, both cases are bounded by $y(t) \leq z(t) \leq \frac{1}{1+t}$, which proves the conjecture (\ref{eq:conjbound}).

\bibliographystyle{unsrt} % We choose the "plain" reference style
\bibliography{refs} % Entries are in the refs.bib file

\appendix

\section{$\Phi_{r}(\eta)$ is convex}\label{app:convex}
We show that $\Phi_r(\eta)$ is convex by using the following equalities:
\begin{equation*}
\begin{cases}
    h(s) = -s - \log(1-s),  \quad s\in[0,1)    \\
    h'(s) = \frac{s}{1-s} \\
    q_r(s) = \frac{s^2}{1-s} - r s^2, \quad r\geq 0\\
        \Phi_r(\eta) = q_r(h^{-1}(\eta)), \quad \eta \in [0,\infty). \\
    \end{cases}
\end{equation*}

If $\eta = h(s)$, then the inverse function obeys $s = h^{-1}(\eta)$. The inverse function rule\footnote{It follows from the chain rule that $h(h^{-1}(s)) = s \Rightarrow \df{}{s} h(h^{-1}(s)) = \df{}{s} s \Rightarrow h'(h^{-1}(s))\left(h^{-1}(s)\right)' = 1 \Rightarrow \left(h^{-1}(s)\right)' = \frac{1}{h'(h^{-1}(s))}$, which is the inverse function rule.} gives:
\begin{equation*}
   \df{s}{\eta} = \df{h^{-1}(\eta)}{\eta} = \frac{1}{\df{h(s)}{s}} = \frac{1-s}{s}
\end{equation*}
Thus, formally,
\begin{equation*}
    \df{\Phi_r(\eta)}{\eta} = \df{q_r(s)}{s}\df{s}{\eta} = \left(\frac{s(2-s)}{(1-s)^2} - 2rs \right)\frac{1-s}{s} = \frac{2-s}{1-s} - 2r(1-s).
\end{equation*}
The second derivative follows as:
\begin{equation*}
    \df{^2 \Phi_r(\eta)}{\eta^2} = \frac{1-s}{s} \df{}{s}\left[\frac{2-s}{1-s} - 2r(1-s)\right] = \frac{1}{s(1-s)} + \frac{2r(1-s)}{s}.
\end{equation*}
Since both $s$ and $1-s$ are strictly larger than zero for $\eta > 0$ and $\Phi_r$ is continuous on $[0,\infty)$ we can conclude that $\Phi_r(\eta)$ is convex on $[0,\infty)$.

\end{document}